\documentclass[letters,fleqn,usenatbib]{mnras}

\usepackage{amsmath}      
\usepackage{amssymb}
\usepackage{graphicx}
\usepackage{url}
\usepackage{hyperref}
\hypersetup{colorlinks=true,linkcolor=blue,citecolor=blue,urlcolor=blue}

\newcommand{\Msun}{\mathrm{M_\odot}}

\newcommand{\zeq}{z_{\rm eq}}
\newcommand{\ztr}{z_{\rm tr}}
\newcommand{\zcoll}{z_{\rm coll}}
\newcommand{\fPBH}{f_{\rm PBH}}
\newcommand{\fduty}{f_{\rm duty}}
\newcommand{\tSal}{t_{\rm Sal}}
\newcommand{\epsvis}{\varepsilon_{\rm vis}}
\newcommand{\MPBH}{M_{\rm PBH}}
\newcommand{\MBH}{M_{\rm BH}}
\newcommand{\Mh}{M_h}
\newcommand{\Mseed}{M_{\rm seed}}
\newcommand{\Mstar}{M_*}

\title[LRDs and overmassive black holes from PBH seeds]{Little Red Dots and Other Overmassive Black Holes
       from Primordial Black Hole Seeds: A Two-Stage Model for Structure Formation}

\author[M. G. Haehnelt]{
Martin~G.~Haehnelt\thanks{E-mail: haehnelt@ast.cam.ac.uk}
\\
Institute of Astronomy and Kavli Institute for Cosmology, University of Cambridge, Madingley Road, Cambridge CB3~0HA, UK
}

\pubyear{2026}

\newcommand{\alttext}[1]{}
\defcitealias{Mack2007}{Mack et al. 2007}
\defcitealias{Lewis2000}{Lewis et al. 2000}
\begin{document}

\label{firstpage}
\pagerange{\pageref{firstpage}--\pageref{lastpage}}

\maketitle

\begin{abstract}
JWST has revealed a population of compact, red sources at $z \sim 4$--$10$, the
Little Red Dots (LRDs), many hosting broad-line active galactic nuclei with black
holes overmassive relative to their stellar hosts.
Other JWST broad-line AGN, including Little Blue Dots and GN-z11, host similarly
overmassive black holes, while compact stellar systems of comparable baryonic mass
show little evidence of an overmassive central black hole.
We propose that this dichotomy arises from two-stage structure formation
seeded by primordial black holes (PBHs).
In Stage~I, PBHs of $10^3$--$10^4\,\Msun$ accrete dark matter linearly during matter
domination, forming minihaloes in which gas can collapse onto the PBH at
$z \gtrsim 20$, hundreds of Myr before typical $\Lambda$CDM haloes of the same final
baryon mass assemble.
This head start, combined with the high seed mass, allows Eddington-limited growth,
if sustained, to produce overmassive black holes by $z \sim 6$--$10$.
The disappearance of LRDs below $z \sim 4$ would reflect the growth of their hosts in
Stage~II, which disrupts the compact accretion environment that sustains the LRD phase,
while inhomogeneous reionization impedes the entry of late-joining seeds.
The model offers a common origin for overmassive black holes, compact stellar
systems and the most massive black holes of the first billion years.
\end{abstract}

\begin{keywords}
black hole physics -- cosmology: theory -- galaxies: active --
galaxies: high-redshift -- dark matter
\end{keywords}

\section{Introduction}
\label{sec:intro}

The origin of supermassive black holes in the early Universe is a central unsolved
problem in cosmology.
Quasars with black hole masses of ${\sim}10^9\,\Msun$ at $z > 7$
\citep{Mortlock2011,Banados2018,Yang2020,Wolf2026} leave less than a billion years for growth.
Light seeds, the ${\sim}10^2\,\Msun$ remnants of Population~III stars
\citep{Madau2001}, require near-Eddington accretion over essentially the whole
available time. Heavy seeds, ${\sim}10^5\,\Msun$ direct-collapse black holes
\citep{Bromm2003,Lodato2006}, may require strong Lyman--Werner radiation to suppress
H$_2$ cooling, conditions that may be too rare.

JWST has since revealed a population of compact sources at $z \sim 4$--$10$ that are
extremely red in the rest-frame optical, usually with a blue rest-frame UV continuum,
and show broad hydrogen lines from accretion onto a massive black hole
\citep{Matthee2024,Greene2024,Kokorev2023}.
These Little Red Dots (LRDs) host black holes of $10^6$--$10^8\,\Msun$
\citep{Taylor2025a,Juodzbalis2026a,Jones2025}, yet their
low inferred stellar masses often place them one to two orders of magnitude above
the local black hole--bulge relation.
Black holes similarly far above the local relation are found in JWST broad-line AGN
without the red optical continuum, including the Little Blue Dots
\citep{Juodzbalis2026a,Jones2025}, in GN-z11 at $z = 10.6$ \citep{Maiolino2024a} and in
several quasars observed with JWST \citep{Stone2024,Marshall2025}.
LRDs are the most numerous and arguably best-characterised members of this population of
overmassive black holes.
Their number density appears to peak near $z \sim 5$--$6$ and to decline towards
both higher and lower redshift \citep{Kocevski2024,Akins2024}.
At the same time, the large majority of galaxies at comparable redshifts and stellar
masses, many of them just as compact, show no sign of an accreting overmassive black hole
\citep{Morishita2024,Harikane2023,Maiolino2024b}.

We propose that both phenomena follow from the seeding of dark matter minihaloes by
primordial black holes, combined with a two-stage model of early structure
formation.
PBH seeding of early black holes has been modelled semi-analytically
\citep{Dayal2024,DayalMaiolino2026,Ziparo2025} and as assembled PBH clusters
\citep{GarciaBellido2026,ZhangB2026}.
Simulations following seeded haloes from matter--radiation equality exist for PBHs of
$10^5$--$5 \times 10^7\,\Msun$ and find that the overmassive phase ends as the host joins
denser environments \citep{ZhangS2025,ZhangS2026b,ZhangS2026}.
Here we consider lighter seeds of $10^3$--$10^4\,\Msun$ analytically, and argue that the
transition to hierarchical $\Lambda$CDM growth underlies the dichotomy
between LRDs and compact stellar systems and the decline of LRDs below $z \sim 4$.
PBHs of $10^3$--$10^4\,\Msun$, formed in the radiation-dominated era with an
abundance consistent with all current constraints, grow their own dark matter haloes
by linear accretion during matter domination \citep{Mack2007,CarrSilk2018}.
These haloes are in place long before typical $\Lambda$CDM haloes of comparable mass
assemble, and gas can begin to collapse onto the PBH correspondingly early, although
when it does so is uncertain and will differ from halo to halo.
By $z \sim 6$--$10$ the black hole can be orders of magnitude more massive than any
stellar remnant of the same age, while its stellar host starts with only the modest gas reservoir of the early
minihalo.
Unseeded objects typically assemble later under $\Lambda$CDM, form stars efficiently and reach
$z \sim 6$--$10$ as compact stellar systems with ordinary central black holes, if any.
LRDs and other overmassive black holes are thus a consequence of Stage~I. The compact stellar systems are
Stage~II objects of similar baryonic mass but a fundamentally different history.
We adopt the Planck 2018 cosmology \citep{Planck2020}.

\section{Two-Stage Structure Formation}
\label{sec:two-stage}

\begin{figure}
  \centering
  \includegraphics[width=0.95\columnwidth]{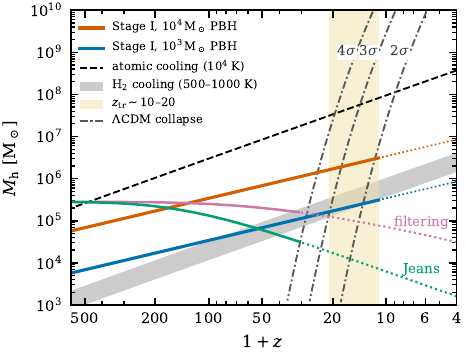}
  \caption{%
    Stage~I halo mass (equation~\ref{eq:halo_growth}) for $\MPBH = 10^3$ (blue) and
    $10^4\,\Msun$ (orange), dotted below $z = 10$ where Stage~I has ended.
    Grey band and dashed line: minimum H$_2$ ($T_{\rm vir} = 500$--$1000$~K, no
    Lyman--Werner background or streaming) and atomic ($10^4$~K) cooling masses \citep{Barkana2001}. Grey dash-dotted
    curves: masses of $2\sigma$, $3\sigma$ and $4\sigma$ $\Lambda$CDM peaks collapsing at each
    redshift (spherical collapse, $\delta_{\rm c} = 1.686$, with the transfer function of
    \citealt{Eisenstein1998}, computed with \textsc{colossus}; \citealt{Diemer2018}).
    Green and pink curves: Jeans and filtering (linear, \citealt{Gnedin1998}) masses
    of gas at mean density with the thermal history of \textsc{camb} \citep{Lewis2000}, as total masses, dotted below $z = 30$ where neglected
    heating by the first sources makes them unreliable.
    The yellow strip marks $\ztr \sim 10$--$20$.
  }
  \label{fig:tracks}
  \alttext{Log--log plot of mass against $1+z$. Two rising straight lines show the dark matter halo masses grown by primordial black holes of $10^3$ and $10^4$ solar masses, increasing towards lower redshift. A grey band and a dashed line mark the masses needed for molecular-hydrogen and atomic cooling, three grey curves show the masses of $2\sigma$, $3\sigma$ and $4\sigma$ standard haloes collapsing at each redshift, and green and pink curves show the Jeans and filtering masses of the gas. A yellow strip marks redshifts 10 to 20.}
\end{figure}

Dark matter begins to cluster around PBHs immediately after matter--radiation
equality ($\zeq \approx 3400$).
During matter domination a PBH of mass $\MPBH$ accretes, linearly to a good
approximation (\citetalias{Mack2007}; \citealt{CarrSilk2018,Carr2026}), a dark matter halo of mass
\begin{equation}
  \Mh(z) = \MPBH\,\frac{\zeq}{1+z} \,,
  \label{eq:halo_growth}
\end{equation}
where the coefficient is of order unity and $\Mh$ is taken as the total mass once
baryons follow the dark matter.
This Stage~I growth continues until the seeded halo is overtaken by the ambient
$\Lambda$CDM density field, at the transition redshift $\ztr \sim 10$--$20$ where its
mass track crosses the scale on which $2$--$3\sigma$ perturbations collapse
(Fig.~\ref{fig:tracks}).
PBHs are not correlated with these peaks, and in a typical environment the transition
comes considerably later.
Only seeds in the rarer overdense regions gain Stage~II gas early enough to reach LRD
masses by $z \gtrsim 5$.
Stage~II begins when the seeded minihalo merges with a $\Lambda$CDM halo of comparable
mass. The PBH and its dense core sink rapidly to the centre, and from then on growth is
governed by hierarchical assembly, as for a massive seed in $\Lambda$CDM.

The critical event within Stage~I is the onset of gas cooling.
Atomic cooling requires $T_{\rm vir} \gtrsim 10^4$~K, i.e. a few
$\times\,10^7$--$10^8\,\Msun$ at $z \sim 10$--$20$, whereas H$_2$ cools gas at
$T_{\rm vir} \sim 500$--$1000$~K, i.e. ${\sim}1$--$3 \times 10^5\,\Msun$ at $z = 20$
\citep{Barkana2001}.
A $10^4\,\Msun$ PBH has a $1.5 \times 10^6\,\Msun$ halo with $T_{\rm vir} \sim 3000$~K
at $z = 22$, above the H$_2$ cooling mass at all redshifts of interest. A
$10^3\,\Msun$ PBH has ${\sim}1.5 \times 10^5\,\Msun$ and $T_{\rm vir} \sim 600$~K at
$z = 22$, falling below 500~K near $z \sim 11$, and is only marginally able to cool.

The redshift $\zcoll$ at which gas first collapses onto the PBH is therefore set by
gas physics. Baryons, thermally coupled to the CMB until $z \sim 150$ and heated by
radiation from the accreting PBH, must settle into the potential well and form
enough H$_2$ to cool within a Hubble time.
The Stage~I halo of a $10^4\,\Msun$ seed exceeds both the Jeans mass and the
filtering mass \citep{Gnedin1998}, which accounts for the thermal history of the
gas, at all $z \lesssim 130$ (Fig.~\ref{fig:tracks}). For a $10^3\,\Msun$ seed, gas
can settle onto it only at $z \lesssim 25$--$50$.
Both neglect baryon--dark matter streaming \citep{Tseliakhovich2010} and heating by the
first sources and by the PBH, which would delay gas collection, and the density cusp
around the PBH and H$_2$ self-shielding, which would favour cooling.
A full treatment is beyond the scope of this Letter. For illustrative purposes we adopt $\zcoll \sim 20$--$25$ for $10^4\,\Msun$ seeds
and, as a limiting late case, $\zcoll \sim 10$--$12$ for $10^3\,\Msun$ seeds.

Stage~I haloes are in place earlier than all but the rarest $\Lambda$CDM haloes of
the same mass.
$\Lambda$CDM H$_2$-cooling minihaloes of $10^5$--$10^6\,\Msun$ form at
$z \sim 18$--$28$ only as $3$--$4\sigma$ peaks, and should host Population~III stars whose
remnants are only 10--100\,$\Msun$.
Haloes of ${\sim}10^8$--$10^{9}\,\Msun$, the progenitors of LRD hosts, likely assemble as
$2$--$3\sigma$ peaks near $z \sim 8$--$12$.
A PBH-seeded system may by then have been accreting onto a $10^4\,\Msun$ seed
for ${\sim}200$--$500$~Myr, depending on when its gas collapsed.
On its own a Stage~I halo never grows beyond $\MPBH\,\zeq$, a few $10^7\,\Msun$ for the
heaviest seeds considered here, so reaching these masses requires the $\Lambda$CDM
hierarchy.
A Population~III remnant in a rare early minihalo could start as early, so the advantage of
the Stage~I pathway over light seeds is the factor $10^2$--$10^3$ in seed mass.

\section{Overmassive Black Holes as Stage I Products}
\label{sec:lrds}

LRDs combine a steeply red rest-frame optical continuum and half-light radii of order
$10^2$~pc with broad Balmer lines implying virial black hole masses of
$10^6$--$10^8\,\Msun$ in hosts of $10^7$--$10^9\,\Msun$ \citep{Greene2024,Matthee2024}.
The two-stage model addresses the black hole masses, the mass ratios and the compactness.

\begin{figure}
  \centering
  \includegraphics[width=0.95\columnwidth]{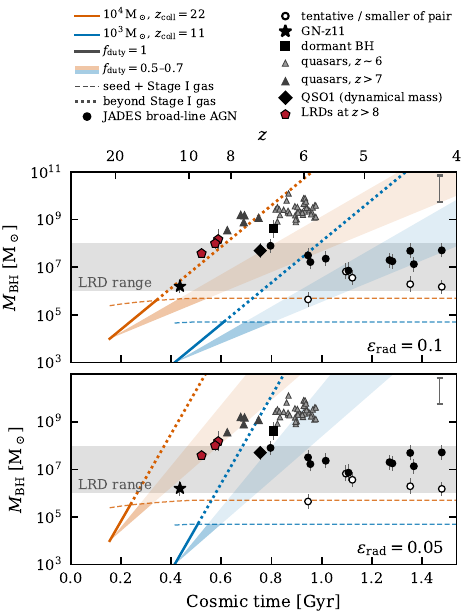}
  \caption{%
    Black hole growth for a $10^4\,\Msun$ seed from $\zcoll = 22$ (orange) and a
    $10^3\,\Msun$ seed from $\zcoll = 11$ (blue), for $\varepsilon_{\rm rad} = 0.1$
    (top) and $0.05$ (bottom), with $\tSal = 450\,\varepsilon_{\rm rad}/(1-\varepsilon_{\rm rad})$~Myr
    and no feedback. Beyond the dashed curves (seed plus all Stage~I gas) growth requires Stage~II gas.
    The tracks are illustrative. An earlier start shifts them to the left (by 0.06~Gyr for
    $\zcoll = 30$ and 0.11~Gyr for $\zcoll = 50$), a different seed mass shifts them
    vertically, and $\fduty$ and $\varepsilon_{\rm rad}$ set their slope.
    Data: JADES broad-line AGN \citep{Maiolino2024b}, GN-z11 \citep{Maiolino2024a}, the
    dormant black hole at $z = 6.68$ \citep{Juodzbalis2024}, Abell2744-QSO1 \citep{Juodzbalis2026},
    LRDs at $z > 8$ \citep{Kokorev2023,Tripodi2025,Taylor2025b} and quasars
    \citep{Mazzucchelli2023,Mortlock2011,Banados2018,Yang2020,Wang2021,Wolf2026}, with
    H$\beta$ masses for J0148+0600 and J1120+0641 \citep{Yue2024}.
    Error bars include the virial scatter of ${\sim}0.3$~dex (${\sim}0.55$~dex for quasars).
    Grey band: LRD black hole masses.
  }
  \label{fig:growth}
  \alttext{Two stacked panels of black hole mass against cosmic time up to 1.5~Gyr, for radiative efficiencies of 0.1 (top) and 0.05 (bottom). Orange and blue lines and bands show exponential growth from seeds of $10^4$ and $10^3$ solar masses starting at redshifts 22 and 11. Measured black hole masses of JWST broad-line active galactic nuclei, GN-z11, a dormant black hole, Abell2744-QSO1, three Little Red Dots at redshifts above 8 and luminous quasars at redshifts 6 to 7.6 are overplotted, and a grey band marks the range of Little Red Dot black hole masses.}
\end{figure}

As an illustration, let a $10^4\,\Msun$ PBH collapse its first gas cloud at $\zcoll \sim 22$, when the
Universe is ${\sim}160$~Myr old, and accrete near the Eddington rate with a Salpeter
e-folding time \citep{Salpeter1964} $\tSal = 0.05$~Gyr ($\varepsilon_{\rm rad} = 0.1$).
Sustained accretion over the ${\sim}770$~Myr to $z = 6$ would give
\begin{equation}
  \MBH(z{=}6) = \Mseed \exp\!\left(\frac{\Delta t}{\tSal}\right)
             \approx 10^4 \times e^{15.5}
             \approx 5 \times 10^{10}\,\Msun.
  \label{eq:bh_growth}
\end{equation}
A duty cycle $\fduty \sim 0.5$--$0.7$ gives
$\MBH(z=6) \sim 2 \times 10^7$--$5 \times 10^8\,\Msun$, covering the upper part of the
observed range and extending towards the quasars
(Fig.~\ref{fig:growth}).
Feedback from accretion is likely to make growth intermittent, with reported duty cycles as low as a
few per cent in low-density gas
\citep{Park2012}; $\fduty = 0.5$--$0.7$ assumes the dense,
low-angular-momentum inflow expected in Stage~I haloes.
Simulations of seed black holes in early haloes reach opposite conclusions on whether
such growth is sustained \citep[e.g.][]{Alvarez2009,Mehta2026}, and none yet follows
$10^3$--$10^4\,\Msun$ PBHs in their own minihaloes, so the duty cycle remains an
assumption of the model.
Seeded haloes will span a range of $\zcoll$, duty cycles and radiative efficiencies, and
flux-limited samples preferentially contain the black holes that grew most, so the
observed population should trace the upper envelope of such tracks.
If growth instead began only near $z \sim 12$, the same duty cycles would give
$3 \times 10^6$--$3 \times 10^7\,\Msun$ by $z = 6$, still within the LRD range but short of
the $z > 8$ LRDs and the quasars.
A $10^3\,\Msun$ seed collapsing at $\zcoll \sim 11$ reaches only
${\sim}2 \times 10^5$--$10^6\,\Msun$ by $z = 6$ for the same duty cycle and enters the LRD
range near $z \sim 5$--$6$.
In both cases the black hole outgrows the gas of its own Stage~I halo
(Fig.~\ref{fig:growth}): at $\varepsilon_{\rm rad} = 0.1$ a $10^4\,\Msun$ seed
exhausts the ${\sim}5 \times 10^5\,\Msun$ of gas gathered by its minihalo by
$z \sim 9$--$11$ for $\fduty = 0.5$--$0.7$, so LRD-scale masses require gas
supplied in Stage~II.
For $\varepsilon_{\rm rad} = 0.05$ the e-folding time halves to ${\sim}24$~Myr and
growth becomes limited by gas supply rather than by the Eddington rate;
$10^4\,\Msun$ seeds then reach LRD masses by $z \sim 10$--$13$ if gas is available,
and even $10^3\,\Msun$ seeds become viable LRD progenitors.
Super-Eddington phases would help further, but the head start and high seed mass
greatly reduce the need for them, particularly if $\varepsilon_{\rm rad}$ is somewhat
below the canonical 0.1
($\approx 0.06$ for a non-spinning black hole, and lower still for photon-trapping
slim discs at high accretion rates; \citealt{Abramowicz1988}).
The black holes observed with JWST at $z \gtrsim 4$
\citep{Maiolino2024a,Maiolino2024b,Juodzbalis2024,Juodzbalis2026} lie within the
range of these tracks. GN-z11 ($\MBH \approx 1.6 \times 10^6\,\Msun$ at $z = 10.6$)
already exceeds the Stage~I gas supply of a $10^4\,\Msun$ seed and requires
near-continuous accretion together with additional gas.
The LRDs at $z = 8.5$--$9.3$ with
$\MBH \approx 4 \times 10^7$--$1.5 \times 10^8\,\Msun$
\citep{Kokorev2023,Tripodi2025,Taylor2025b} lie at or above even the $\fduty = 1$ track
for $\varepsilon_{\rm rad} = 0.1$, requiring gas collapse before $z \sim 22$ or
$\varepsilon_{\rm rad} < 0.1$, but within the $\fduty = 0.5$--$0.7$ band for
$\varepsilon_{\rm rad} = 0.05$.
The luminous quasars at $z \sim 6$ ($\MBH \sim 10^9$--$10^{10}\,\Msun$;
\citealt{Mazzucchelli2023}) require $\fduty \gtrsim 0.7$ at
$\varepsilon_{\rm rad} = 0.1$, and the four at $z > 7.5$, up to $z = 8.13$
\citep{Banados2018,Yang2020,Wang2021,Wolf2026}, exceed continuous Eddington growth from
$\zcoll \sim 20$--$25$ by factors of up to ${\sim}5$, requiring gas collapse at $z \gtrsim 35$, which
Fig.~\ref{fig:tracks} allows for $10^4\,\Msun$ seeds, or
$\varepsilon_{\rm rad} < 0.1$.
For $\varepsilon_{\rm rad} = 0.05$ a duty cycle of ${\sim}0.5$ suffices.

\begin{figure}
  \centering
  \includegraphics[width=0.95\columnwidth]{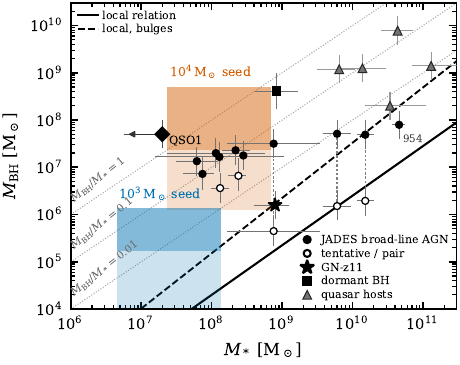}
  \caption{%
    Black hole versus stellar mass.
    Shaded boxes: the model for the seeds of Fig.~\ref{fig:growth} at $z = 6$ (dark) and
    $z = 6$--$8$ (pale), with $\MBH$ for
    $\fduty = 0.5$--$0.7$ ($\varepsilon_{\rm rad} = 0.1$) and $\Mstar$ equal to
    $10^2$--$3 \times 10^3$ times the original minihalo gas mass.
    Symbols as in Fig.~\ref{fig:growth}, with dashed lines joining candidate pairs;
    the stellar mass of Abell2744-QSO1 is a dynamical upper limit \citep{Juodzbalis2026}.
    Grey triangles: $z \gtrsim 6$ quasars with JWST-detected hosts
    (\citealt{Ding2023,Yue2024}; $\MBH$ uncertainties 0.3~dex).
    Solid and dashed lines: local relations of \citet{Reines2015} and
    \citet{Kormendy2013}; dotted lines: constant $\MBH/\Mstar$.
  }
  \label{fig:mbhmstar}
  \alttext{Log--log plot of black hole mass against host stellar mass. Orange and blue shaded boxes show the model predictions for seeds of $10^4$ and $10^3$ solar masses, lying well above the local relations shown as solid and dashed lines. JWST broad-line active galactic nuclei, GN-z11, a dormant black hole, Abell2744-QSO1 and quasars with measured host masses are overplotted, and dotted lines mark black hole to stellar mass ratios of 1, 0.1 and 0.01.}
\end{figure}

The stellar host, by contrast, starts small.
At $z = 22$ a $1.5 \times 10^6\,\Msun$ halo contains ${\sim}2.3 \times 10^5\,\Msun$
of gas ($f_b \approx 0.16$).
Most of the observed stellar mass must therefore form in Stage~II.
Assuming growth by a factor of $10^2$--$3 \times 10^3$ through inflows and mergers in Stage~II
gives $\Mstar \sim 2 \times 10^7$--$7 \times 10^8\,\Msun$ by $z \sim 6$, so
$\MBH/\Mstar \sim 0.03$--$20$ at $z = 6$, far above the local ${\sim}0.001$
(Fig.~\ref{fig:mbhmstar}). Slower Stage~I growth in haloes with large baryon--dark
matter streaming velocities and the range of Stage~II merger histories will broaden this
further.
The dynamically measured black hole in the LRD Abell2744-QSO1 at $z = 7.04$
($\MBH \approx 5 \times 10^7\,\Msun$, $\Mstar < 2 \times 10^7\,\Msun$) lies at the
low-stellar-mass edge of the predicted region. \citet{Juodzbalis2026} similarly conclude that
only heavy seeds, such as direct-collapse or primordial black holes, can account
for it.
Most JADES broad-line AGN instead have hosts of $10^8$--$10^{10}\,\Msun$
\citep{Maiolino2024b}, between the model and the local relation, as expected if
their hosts have already grown in Stage~II or if they are not PBH-seeded.
Luminous $z \gtrsim 6$ quasars with JWST-detected hosts of
$10^{10}$--$10^{11}\,\Msun$ \citep{Ding2023,Yue2024} lie further towards the local
relation, at $\MBH/\Mstar \sim 0.006$--$0.2$.

The Stage~I core can be expected to be compact and to carry little angular momentum.
The gas collapses into a potential well of virial radius ${\sim}100$--$200$~pc, and a
halo grown by nearly spherical infall onto a point mass acquires little spin from tidal
torques \citep{White1984} and undergoes no mergers before $\ztr$.
Settling the question of whether the compactness survives the arrival of Stage~II gas and stars will require
simulations.
With a black hole whose sphere of influence is tens of parsecs for $10^7\,\Msun$,
comparable to the size of its host, seeded systems have a deeper central potential. They
should thus reach higher gas and column densities than unseeded haloes of the same mass, which
may help to explain why they look so different spectroscopically.

\section{The Dichotomy: Overmassive Black Holes versus Compact Stellar Systems}
\label{sec:dichotomy}

The model predicts two populations among objects of similar baryonic mass at
$z \sim 4$--$10$.
A minority, the PBH-seeded systems, arrive at $z \sim 6$--$10$ as LRDs or other hosts of
overmassive black holes with $\MBH/\Mstar \gtrsim 0.01$.
The far more numerous unseeded systems assemble under $\Lambda$CDM and arrive as compact stellar systems
(CSSs), whose central black holes, if any, have grown from stellar-remnant seeds of
$10$--$100\,\Msun$, which reach the upper part of the LRD mass range by $z \sim 6$
only with near-continuous Eddington accretion from birth.
Note that the absence of broad lines does not exclude a black hole, and seeded systems outside
their accreting phase would be counted among the CSSs.

\begin{figure}
  \centering
  \includegraphics[width=0.95\columnwidth]{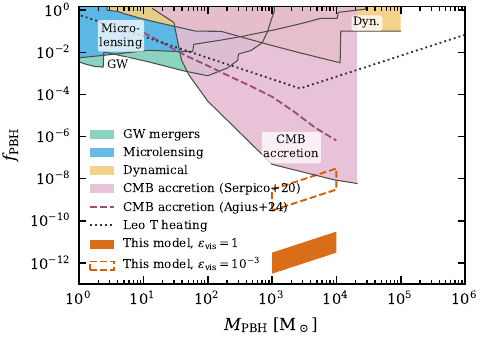}
  \caption{%
    Constraints on $\fPBH$ from the PBHbounds compilation \citep[][and references therein]{Kavanagh2019}: CMB
    limits on accreting PBHs with dark matter dressing \citep{Serpico2020}, the
    benchmark of \citet{Agius2024} (dashed), Leo~T heating (dotted), and dynamical, microlensing and gravitational-wave
    bounds (the published CMB curve ends at $2 \times 10^4\,\Msun$).
    Filled band: abundance matching $n_{\rm LRD} = 10^{-5}$--$10^{-4}\,\mathrm{Mpc}^{-3}$
    for $\epsvis = 1$; dashed band: the same for $\epsvis = 10^{-3}$, which crosses the
    \citet{Serpico2020} bound at $10^4\,\Msun$.
  }
  \label{fig:fpbh}
  \alttext{Log--log plot of the fraction of dark matter in primordial black holes against black hole mass from 1 to $10^6$ solar masses. Shaded regions show values excluded by microlensing, gravitational waves, dynamical effects and accretion limits from the cosmic microwave background. Between $10^3$ and $10^4$ solar masses, a filled orange band from about $3 \times 10^{-13}$ to $3 \times 10^{-11}$ shows the abundance required to explain Little Red Dots for a visible fraction of 1, well below the existing limits; a dashed orange outline from about $3 \times 10^{-10}$ to $3 \times 10^{-8}$ shows the same for a visible fraction of $10^{-3}$, crossing the cosmic microwave background accretion limit at $10^4$ solar masses.}
\end{figure}

The probability that a halo hosts a PBH seed scales with
$n_{\rm PBH} = \fPBH\,\rho_{\rm DM}/\MPBH$.
Only the fraction $\epsvis$ of seeded systems in the LRD-visible phase (near-Eddington
accretion in a compact, low-$\Mstar$ host, within survey selection) is counted, so
$n_{\rm LRD} \approx \epsvis\, n_{\rm PBH}$ with $\epsvis \le \fduty$, further reduced by
the fraction of seeds that have entered Stage~II.
Little Blue Dots, with similarly overmassive black holes but without the red optical
continuum, may be the same seeded systems seen with less obscuration, as in the
unification of LRDs as obscured Little Blue Dots by \citet{Madau2026}.
In that case $\epsvis$ would cover both and $n_{\rm LRD}$ the combined abundance of the two
populations, raising the required $\fPBH$ accordingly.
With $\rho_{\rm DM} \approx 3.3 \times 10^{10}\,\Msun\,\mathrm{Mpc}^{-3}$ (comoving),
matching the observed ${\sim}10^{-5}$--$10^{-4}\,\mathrm{Mpc}^{-3}$
\citep{Matthee2024,Kocevski2024} requires
$\fPBH \sim (0.3$--$30) \times 10^{-12}\,\epsvis^{-1}$ for $10^3$--$10^4\,\Msun$.
Since only a small fraction of seeded haloes, those in sufficiently overdense regions,
have entered Stage~II by $z \sim 8$ (Section~\ref{sec:two-stage}), $\epsvis$ is likely
well below unity.
For $\epsvis \sim 0.01$ the required $\fPBH$ would be well above the $\fPBH \lesssim 10^{-12}$
inferred by \citet{Dayal2024} from the masses of the highest-redshift JWST black holes,
but still below current bounds, by a factor of a few at $10^4\,\Msun$ and more than two
orders of magnitude at $10^3\,\Msun$ (Fig.~\ref{fig:fpbh}, see \citealt{Carr2021} for a review). Conversely, the CMB accretion bound of \citet{Serpico2020}
requires $\epsvis \gtrsim 4 \times 10^{-4}$--$4 \times 10^{-3}$ for $10^4\,\Msun$
seeds, so the visible fraction cannot be arbitrarily small.
LRDs are thus rare because they trace the sparse PBH-seeded minihaloes, without
invoking special baryonic conditions.

The coexistence of LRDs and CSSs at similar baryonic masses and redshifts is hard to
explain with purely baryonic physics.
Classical direct-collapse models assume that heavy seeds form only where a Lyman--Werner background
suppresses H$_2$ cooling, a rare and geometrically specific configuration whose
products need not share a mass scale with ordinary CSSs, while stellar-remnant models
predict generally lower values of $\MBH/\Mstar$.
In the PBH model the division is set not by baryonic conditions but by the stochastic
placement of PBHs in the initial dark matter density field.

\section{The Decline of LRDs at \lowercase{$z < 4$}}
\label{sec:decline}

LRDs appear to decline rapidly below $z \sim 4$--$5$ \citep{Kocevski2024,Akins2024,Matthee2024,Zhang2026},
their reported number density falling by more than an order of magnitude between $z \sim 5$
and $z \sim 3$, very different from the overall AGN luminosity function and inconsistent with
simple duty-cycle fading.

A seeded minihalo grows in near isolation until it is subsumed into the
$\Lambda$CDM hierarchy, progressively from $z \sim 20$ onwards, earliest in the
densest environments.
As its Stage~II host grows, the system gradually loses the conditions for the LRD
phase. The compact accretion environment is disrupted as gas competes with
large-scale inflows, outflows and tidal effects. The host builds stellar mass through
the merger tree, driving $\MBH/\Mstar$ toward the local relation. Finally, feedback from
the now-massive black hole suppresses its own accretion, turning the LRD into a more
conventional, lower-luminosity AGN.
These effects act progressively, lagging the Stage~I--II transition by the time
Stage~II assembly needs to raise $\Mstar$ and feedback to regulate accretion,
so the population declines over $z \sim 6$--$4$ rather than vanishing at $\ztr$, as also
found for PBH-seeded haloes in simulations \citep[][see also \citealt{ZhangB2026}]{ZhangS2026b}.
Entering the LRD phase should also become progressively more difficult as inhomogeneous
reionization proceeds, because seeded haloes that join the hierarchy late are not
massive enough to accrete photo-heated gas \citep{Efstathiou1992,Okamoto2008,Katz2020}.
The frequent blue companions of LRDs fit this picture. UV-bright
companions lie within a few kpc of ${\sim}40$ per cent of LRDs \citep{Baggen2026}, more
often than around matched control galaxies \citep{PacucciUrry2026}, and those with
spectra are young, metal-poor starbursts that should merge with the LRD
within a few hundred Myr \citep{PacucciRinaldi2026}. They would be
Stage~II $\Lambda$CDM haloes merging with the PBH-seeded system, rather
than the Lyman--Werner sources for direct collapse.

Seeds of $10^3\,\Msun$ cool later than those of $10^4\,\Msun$ and produce LRDs at lower
redshift with lower black hole masses, so the LRD number density at any epoch samples
a range of PBH masses.

\section{Discussion and Conclusions}
\label{sec:conclusions}

The model has distinct observational signatures and makes several testable predictions.
(i)~$\MBH/\Mstar$ of LRDs and other overmassive black holes should increase with
redshift, with the most extreme overmassive systems at $z \gtrsim 7$ tracing the
earliest-collapsing $10^4\,\Msun$ seeds. For JWST broad-line AGN this ratio rises by
${\sim}2$~dex between $z \approx 3.5$ and $6.5$ \citep{Jones2025}.
(ii)~LRDs should occupy moderately overdense regions, but less dense than those of AGN
of comparable luminosity without PBH seeds,
since a seeded black hole does not need a massive host halo to reach the same mass.
Clustering measurements support this. LRDs at $z > 4$ are less strongly clustered than
galaxies of similar brightness, with halo masses rising from ${\sim}10^{10}\,\Msun$ at $z \sim 6.5$ to
${\sim}10^{11.3}\,\Msun$ at $z \sim 3.5$, where they also approach the local
$\MBH$--$\Mstar$ relation \citep{Zhang2026}, well below the haloes of comparably
luminous quasars \citep{Pizzati2025}, although at least one LRD at $z = 7.3$ lies in a
large overdensity \citep{Schindler2025}, as expected for seeds subsumed particularly early.
(iii)~Seeded systems that have entered Stage~II but are outside their LRD phase should appear at
$z \sim 5$--$7$ as galaxies hosting dormant or weakly accreting overmassive black
holes, in numbers at least comparable to those of LRDs. A first example may have
been found at $z = 6.68$ \citep{Juodzbalis2024}.
(iv)~Seeds in typical environments join the hierarchy late and gas-poor and typically do not
become LRDs. Their descendants should be found preferentially in faint field galaxies at low
redshift, hosting black holes well above the local relation, whereas most such galaxies
should host stellar-seeded black holes, if any, consistent with the low black hole
occupation fraction of dwarf galaxies \citep{Zou2025}.
Accreting PBHs in Stage~I minihaloes, unless as X-ray weak as LRDs and Little Blue Dots, would also heat
the intergalactic gas earlier than in $\Lambda$CDM, with signatures in the 21-cm signal
at $z \gtrsim 15$ \citep{Mena2019}.

The tightest bound, from CMB limits on accreting PBHs, is $\fPBH \lesssim 5 \times 10^{-8}$ at $10^3\,\Msun$ and
$\lesssim 8 \times 10^{-9}$ at $10^4\,\Msun$ \citep{Serpico2020}, relaxed by two to
three orders of magnitude for other accretion models (\citealt{Agius2024};
Fig.~\ref{fig:fpbh}).
PBHs of these masses form at $T \sim 2$--$6$~MeV, shortly before big bang
nucleosynthesis. Formation from Gaussian fluctuations is constrained by CMB
$\mu$-distortion limits \citep{Carr2021}, which non-Gaussian fluctuations or bubble
scenarios \citep{Dolgov1993,Garriga2016} avoid.
The two-stage scenario is agnostic about their formation.
The framework also addresses the seeding problem for the most massive quasars. PBH
seeds that produce LRDs at $z \sim 6$--$10$ continue to grow in Stage~II and can
account for the $10^9$--$10^{10}\,\Msun$ black holes of the highest-redshift quasars
possibly even without super-Eddington accretion.

Unless the large $\MBH/\Mstar$ ratios are systematically overestimated, which has been argued to be unlikely
for the population as a whole albeit possible for individual objects
\citep{Juodzbalis2026,Scholtz2026}, PBH seeds appear to be a compelling and perhaps even unavoidable explanation.
LRDs and other overmassive black holes, compact stellar systems of comparable mass
and the most massive high-redshift quasars may thus all be facets of one mechanism: the seeding of cosmic
structure by PBHs and the two-stage assembly that follows.

\section*{Acknowledgements}

This is the author's first foray into using AI when writing a paper, made possible by Anthropic's generous 10\,000 scientists plan and the persistent encouragement of Piero Madau to try Claude. A talk by Luis Ho, as well as other talks at the conference `Early Galaxies and Infant Black Holes -- Formation and Growth at Cosmic Dawn' at the Accademia dei Lincei, convinced the author to write this up.
The author thanks Girish Kulkarni for helpful discussions, and George Efstathiou and Roberto Maiolino for very helpful comments on an earlier version of the manuscript.

This work made use of the large language model Claude (Anthropic). Claude was used to help develop the analytic estimates and draft and edit the text, write the code for the calculations and figures, search the literature and check the references. The scientific ideas are the author's, who checked the calculations, figures, references and text and takes full responsibility for the content of the paper.

This work also made use of \textsc{astropy} \citep{Astropy2022}, \textsc{camb} \citepalias{Lewis2000}, \textsc{colossus} \citep{Diemer2018}, \textsc{matplotlib} \citep{Hunter2007}, \textsc{numpy} \citep{Harris2020} and \textsc{scipy} \citep{Virtanen2020}.

\section*{Data Availability}

No new observational or simulation data were generated.

\bibliographystyle{mnras}
\bibliography{lrd_pbh_mnras_v4}

\begin{thebibliography}{}
\makeatletter
\relax
\def\mn@urlcharsother{\let\do\@makeother \do\$\do\&\do\#\do\^\do\_\do\%\do\~}
\def\mn@doi{\begingroup\mn@urlcharsother \@ifnextchar [ {\mn@doi@}
  {\mn@doi@[]}}
\def\mn@doi@[#1]#2{\def\@tempa{#1}\ifx\@tempa\@empty \href
  {http://dx.doi.org/#2} {doi:#2}\else \href {http://dx.doi.org/#2} {#1}\fi
  \endgroup}
\def\mn@eprint#1#2{\mn@eprint@#1:#2::\@nil}
\def\mn@eprint@arXiv#1{\href {http://arxiv.org/abs/#1} {{\tt arXiv:#1}}}
\def\mn@eprint@dblp#1{\href {http://dblp.uni-trier.de/rec/bibtex/#1.xml}
  {dblp:#1}}
\def\mn@eprint@#1:#2:#3:#4\@nil{\def\@tempa {#1}\def\@tempb {#2}\def\@tempc
  {#3}\ifx \@tempc \@empty \let \@tempc \@tempb \let \@tempb \@tempa \fi \ifx
  \@tempb \@empty \def\@tempb {arXiv}\fi \@ifundefined
  {mn@eprint@\@tempb}{\@tempb:\@tempc}{\expandafter \expandafter \csname
  mn@eprint@\@tempb\endcsname \expandafter{\@tempc}}}

\bibitem[\protect\citeauthoryear{{Abramowicz}, {Czerny}, {Lasota}  \&
  {Szuszkiewicz}}{{Abramowicz} et~al.}{1988}]{Abramowicz1988}
{Abramowicz} M.~A.,  {Czerny} B.,  {Lasota} J.~P.,   {Szuszkiewicz} E.,  1988,
  \mn@doi [\apj] {10.1086/166683}, \href
  {https://scixplorer.org/abs/1988ApJ...332..646A} {332, 646}

\bibitem[\protect\citeauthoryear{{Agius}, {Essig}, {Gaggero}, {Scarcella},
  {Suczewski}  \& {Valli}}{{Agius} et~al.}{2024}]{Agius2024}
{Agius} D.,  {Essig} R.,  {Gaggero} D.,  {Scarcella} F.,  {Suczewski} G.,
  {Valli} M.,  2024, \mn@doi [\jcap] {10.1088/1475-7516/2024/07/003}, \href
  {https://scixplorer.org/abs/2024JCAP...07..003A} {2024, 003}

\bibitem[\protect\citeauthoryear{{Akins} et~al.,}{{Akins}
  et~al.}{2025}]{Akins2024}
{Akins} H.~B.,  et~al., 2025, \mn@doi [\apj] {10.3847/1538-4357/ade984}, \href
  {https://scixplorer.org/abs/2025ApJ...991...37A} {991, 37}

\bibitem[\protect\citeauthoryear{{Alvarez}, {Wise}  \& {Abel}}{{Alvarez}
  et~al.}{2009}]{Alvarez2009}
{Alvarez} M.~A.,  {Wise} J.~H.,   {Abel} T.,  2009, \mn@doi [\apjl]
  {10.1088/0004-637X/701/2/L133}, \href
  {https://scixplorer.org/abs/2009ApJ...701L.133A} {701, L133}

\bibitem[\protect\citeauthoryear{{Astropy Collaboration}}{{Astropy
  Collaboration}}{2022}]{Astropy2022}
{Astropy Collaboration} 2022, \mn@doi [\apj] {10.3847/1538-4357/ac7c74}, \href
  {https://scixplorer.org/abs/2022ApJ...935..167A} {935, 167}

\bibitem[\protect\citeauthoryear{{Ba{\~n}ados} et~al.,}{{Ba{\~n}ados}
  et~al.}{2018}]{Banados2018}
{Ba{\~n}ados} E.,  et~al., 2018, \mn@doi [\nat] {10.1038/nature25180}, \href
  {https://scixplorer.org/abs/2018Natur.553..473B} {553, 473}

\bibitem[\protect\citeauthoryear{{Baggen}, {Scoggins}, {van Dokkum}, {Haiman},
  {Torralba}  \& {Matthee}}{{Baggen} et~al.}{2026}]{Baggen2026}
{Baggen} J. F.~W.,  {Scoggins} M.~T.,  {van Dokkum} P.,  {Haiman} Z.,
  {Torralba} A.,   {Matthee} J.,  2026, \mn@doi [\apjl]
  {10.3847/2041-8213/ae58a5}, \href
  {https://scixplorer.org/abs/2026ApJ..1002L...4B} {1002, L4}

\bibitem[\protect\citeauthoryear{{Barkana} \& {Loeb}}{{Barkana} \&
  {Loeb}}{2001}]{Barkana2001}
{Barkana} R.,  {Loeb} A.,  2001, \mn@doi [\physrep]
  {10.1016/S0370-1573(01)00019-9}, \href
  {https://scixplorer.org/abs/2001PhR...349..125B} {349, 125}

\bibitem[\protect\citeauthoryear{{Bromm} \& {Loeb}}{{Bromm} \&
  {Loeb}}{2003}]{Bromm2003}
{Bromm} V.,  {Loeb} A.,  2003, \mn@doi [\apj] {10.1086/377529}, \href
  {https://scixplorer.org/abs/2003ApJ...596...34B} {596, 34}

\bibitem[\protect\citeauthoryear{{Carr} \& {Silk}}{{Carr} \&
  {Silk}}{2018}]{CarrSilk2018}
{Carr} B.,  {Silk} J.,  2018, \mn@doi [\mnras] {10.1093/mnras/sty1204}, \href
  {https://scixplorer.org/abs/2018MNRAS.478.3756C} {478, 3756}

\bibitem[\protect\citeauthoryear{{Carr}, {Kohri}, {Sendouda}  \&
  {Yokoyama}}{{Carr} et~al.}{2021}]{Carr2021}
{Carr} B.,  {Kohri} K.,  {Sendouda} Y.,   {Yokoyama} J.,  2021, \mn@doi
  [Reports on Progress in Physics] {10.1088/1361-6633/ac1e31}, \href
  {https://scixplorer.org/abs/2021RPPh...84k6902C} {84, 116902}

\bibitem[\protect\citeauthoryear{{Carr}, {Clesse}, {Garc{\'\i}a-Bellido},
  {Hawkins}  \& {K{\"u}hnel}}{{Carr} et~al.}{2026}]{Carr2026}
{Carr} B.,  {Clesse} S.,  {Garc{\'\i}a-Bellido} J.,  {Hawkins} M.,
  {K{\"u}hnel} F.,  2026, \mn@doi [arXiv e-prints] {10.48550/arXiv.2610.28723},
  \href {https://scixplorer.org/abs/2026arXiv261028723C} {p. arXiv:2610.28723}

\bibitem[\protect\citeauthoryear{{Dayal}}{{Dayal}}{2024}]{Dayal2024}
{Dayal} P.,  2024, \mn@doi [\aap] {10.1051/0004-6361/202451481}, \href
  {https://scixplorer.org/abs/2024A&A...690A.182D} {690, A182}

\bibitem[\protect\citeauthoryear{{Dayal} \& {Maiolino}}{{Dayal} \&
  {Maiolino}}{2026}]{DayalMaiolino2026}
{Dayal} P.,  {Maiolino} R.,  2026, \mn@doi [\aap]
  {10.1051/0004-6361/202555959}, \href
  {https://scixplorer.org/abs/2026A&A...706A..72D} {706, A72}

\bibitem[\protect\citeauthoryear{{Diemer}}{{Diemer}}{2018}]{Diemer2018}
{Diemer} B.,  2018, \mn@doi [\apjs] {10.3847/1538-4365/aaee8c}, \href
  {https://scixplorer.org/abs/2018ApJS..239...35D} {239, 35}

\bibitem[\protect\citeauthoryear{{Ding} et~al.,}{{Ding}
  et~al.}{2023}]{Ding2023}
{Ding} X.,  et~al., 2023, \mn@doi [\nat] {10.1038/s41586-023-06345-5}, \href
  {https://scixplorer.org/abs/2023Natur.621...51D} {621, 51}

\bibitem[\protect\citeauthoryear{{Dolgov} \& {Silk}}{{Dolgov} \&
  {Silk}}{1993}]{Dolgov1993}
{Dolgov} A.,  {Silk} J.,  1993, \mn@doi [\prd] {10.1103/PhysRevD.47.4244},
  \href {https://scixplorer.org/abs/1993PhRvD..47.4244D} {47, 4244}

\bibitem[\protect\citeauthoryear{{Efstathiou}}{{Efstathiou}}{1992}]{Efstathiou1992}
{Efstathiou} G.,  1992, \mn@doi [\mnras] {10.1093/mnras/256.1.43P}, \href
  {https://scixplorer.org/abs/1992MNRAS.256P..43E} {256, 43P}

\bibitem[\protect\citeauthoryear{{Eisenstein} \& {Hu}}{{Eisenstein} \&
  {Hu}}{1998}]{Eisenstein1998}
{Eisenstein} D.~J.,  {Hu} W.,  1998, \mn@doi [\apj] {10.1086/305424}, \href
  {https://scixplorer.org/abs/1998ApJ...496..605E} {496, 605}

\bibitem[\protect\citeauthoryear{{Garc{\'\i}a-Bellido}}{{Garc{\'\i}a-Bellido}}{2026}]{GarciaBellido2026}
{Garc{\'\i}a-Bellido} J.,  2026, \mn@doi [arXiv e-prints]
  {10.48550/arXiv.2607.09201}, \href
  {https://scixplorer.org/abs/2026arXiv260709201G} {p. arXiv:2607.09201}

\bibitem[\protect\citeauthoryear{{Garriga}, {Vilenkin}  \& {Zhang}}{{Garriga}
  et~al.}{2016}]{Garriga2016}
{Garriga} J.,  {Vilenkin} A.,   {Zhang} J.,  2016, \mn@doi [\jcap]
  {10.1088/1475-7516/2016/02/064}, \href
  {https://scixplorer.org/abs/2016JCAP...02..064G} {2016, 064}

\bibitem[\protect\citeauthoryear{{Gnedin} \& {Hui}}{{Gnedin} \&
  {Hui}}{1998}]{Gnedin1998}
{Gnedin} N.~Y.,  {Hui} L.,  1998, \mn@doi [\mnras]
  {10.1046/j.1365-8711.1998.01249.x}, \href
  {https://scixplorer.org/abs/1998MNRAS.296...44G} {296, 44}

\bibitem[\protect\citeauthoryear{{Greene} et~al.,}{{Greene}
  et~al.}{2024}]{Greene2024}
{Greene} J.~E.,  et~al., 2024, \mn@doi [\apj] {10.3847/1538-4357/ad1e5f}, \href
  {https://scixplorer.org/abs/2024ApJ...964...39G} {964, 39}

\bibitem[\protect\citeauthoryear{{Harikane} et~al.,}{{Harikane}
  et~al.}{2023}]{Harikane2023}
{Harikane} Y.,  et~al., 2023, \mn@doi [\apj] {10.3847/1538-4357/ad029e}, \href
  {https://scixplorer.org/abs/2023ApJ...959...39H} {959, 39}

\bibitem[\protect\citeauthoryear{{Harris} et~al.,}{{Harris}
  et~al.}{2020}]{Harris2020}
{Harris} C.~R.,  et~al., 2020, \mn@doi [\nat] {10.1038/s41586-020-2649-2},
  \href {https://scixplorer.org/abs/2020Natur.585..357H} {585, 357}

\bibitem[\protect\citeauthoryear{{Hunter}}{{Hunter}}{2007}]{Hunter2007}
{Hunter} J.~D.,  2007, \mn@doi [Computing in Science and Engineering]
  {10.1109/MCSE.2007.55}, \href
  {https://scixplorer.org/abs/2007CSE.....9...90H} {9, 90}

\bibitem[\protect\citeauthoryear{{Jones} et~al.,}{{Jones}
  et~al.}{2025}]{Jones2025}
{Jones} B.~L.,  et~al., 2025, \mn@doi [arXiv e-prints]
  {10.48550/arXiv.2510.07376}, \href
  {https://scixplorer.org/abs/2025arXiv251007376J} {p. arXiv:2510.07376}

\bibitem[\protect\citeauthoryear{{Juod{\v{z}}balis} et~al.,}{{Juod{\v{z}}balis}
  et~al.}{2024}]{Juodzbalis2024}
{Juod{\v{z}}balis} I.,  et~al., 2024, \mn@doi [\nat]
  {10.1038/s41586-024-08210-5}, \href
  {https://scixplorer.org/abs/2024Natur.636..594J} {636, 594}

\bibitem[\protect\citeauthoryear{{Juod{\v{z}}balis} et~al.,}{{Juod{\v{z}}balis}
  et~al.}{2026a}]{Juodzbalis2026a}
{Juod{\v{z}}balis} I.,  et~al., 2026a, \mn@doi [\mnras]
  {10.1093/mnras/stag086}, \href
  {https://scixplorer.org/abs/2026MNRAS.546ag086J} {546, stag086}

\bibitem[\protect\citeauthoryear{{Juod{\v{z}}balis} et~al.,}{{Juod{\v{z}}balis}
  et~al.}{2026b}]{Juodzbalis2026}
{Juod{\v{z}}balis} I.,  et~al., 2026b, \mn@doi [\nat]
  {10.1038/s41586-026-10579-4}, \href
  {https://scixplorer.org/abs/2026Natur.653.1017J} {653, 1017}

\bibitem[\protect\citeauthoryear{{Katz} et~al.,}{{Katz}
  et~al.}{2020}]{Katz2020}
{Katz} H.,  et~al., 2020, \mn@doi [\mnras] {10.1093/mnras/staa639}, \href
  {https://scixplorer.org/abs/2020MNRAS.494.2200K} {494, 2200}

\bibitem[\protect\citeauthoryear{{Kavanagh}}{{Kavanagh}}{2019}]{Kavanagh2019}
{Kavanagh} B.~J.,  2019, {PBHbounds}, Zenodo,\newline
  \href{https://doi.org/10.5281/zenodo.3538999}{doi:10.5281/zenodo.3538999}

\bibitem[\protect\citeauthoryear{{Kocevski} et~al.,}{{Kocevski}
  et~al.}{2025}]{Kocevski2024}
{Kocevski} D.~D.,  et~al., 2025, \mn@doi [\apj] {10.3847/1538-4357/adbc7d},
  \href {https://scixplorer.org/abs/2025ApJ...986..126K} {986, 126}

\bibitem[\protect\citeauthoryear{{Kokorev} et~al.,}{{Kokorev}
  et~al.}{2023}]{Kokorev2023}
{Kokorev} V.,  et~al., 2023, \mn@doi [\apjl] {10.3847/2041-8213/ad037a}, \href
  {https://scixplorer.org/abs/2023ApJ...957L...7K} {957, L7}

\bibitem[\protect\citeauthoryear{{Kormendy} \& {Ho}}{{Kormendy} \&
  {Ho}}{2013}]{Kormendy2013}
{Kormendy} J.,  {Ho} L.~C.,  2013, \mn@doi [\araa]
  {10.1146/annurev-astro-082708-101811}, \href
  {https://scixplorer.org/abs/2013ARA&A..51..511K} {51, 511}

\bibitem[\protect\citeauthoryear{{Lewis}, {Challinor}  \& {Lasenby}}{{Lewis}
  et~al.}{2000}]{Lewis2000}
{Lewis} A.,  {Challinor} A.,   {Lasenby} A.,  2000, \mn@doi [\apj]
  {10.1086/309179}, \href {https://scixplorer.org/abs/2000ApJ...538..473L}
  {538, 473}

\bibitem[\protect\citeauthoryear{{Lodato} \& {Natarajan}}{{Lodato} \&
  {Natarajan}}{2006}]{Lodato2006}
{Lodato} G.,  {Natarajan} P.,  2006, \mn@doi [\mnras]
  {10.1111/j.1365-2966.2006.10801.x}, \href
  {https://scixplorer.org/abs/2006MNRAS.371.1813L} {371, 1813}

\bibitem[\protect\citeauthoryear{{Mack}, {Ostriker}  \& {Ricotti}}{{Mack}
  et~al.}{2007}]{Mack2007}
{Mack} K.~J.,  {Ostriker} J.~P.,   {Ricotti} M.,  2007, \mn@doi [\apj]
  {10.1086/518998}, \href {https://scixplorer.org/abs/2007ApJ...665.1277M}
  {665, 1277}

\bibitem[\protect\citeauthoryear{{Madau} \& {Maiolino}}{{Madau} \&
  {Maiolino}}{2026}]{Madau2026}
{Madau} P.,  {Maiolino} R.,  2026, \mn@doi [\aap]
  {10.1051/0004-6361/202659606}, \href
  {https://scixplorer.org/abs/2026A&A...714A.276M} {714, A276}

\bibitem[\protect\citeauthoryear{{Madau} \& {Rees}}{{Madau} \&
  {Rees}}{2001}]{Madau2001}
{Madau} P.,  {Rees} M.~J.,  2001, \mn@doi [\apjl] {10.1086/319848}, \href
  {https://scixplorer.org/abs/2001ApJ...551L..27M} {551, L27}

\bibitem[\protect\citeauthoryear{{Maiolino} et~al.,}{{Maiolino}
  et~al.}{2024a}]{Maiolino2024a}
{Maiolino} R.,  et~al., 2024a, \mn@doi [\nat] {10.1038/s41586-024-07052-5},
  \href {https://scixplorer.org/abs/2024Natur.627...59M} {627, 59}

\bibitem[\protect\citeauthoryear{{Maiolino} et~al.,}{{Maiolino}
  et~al.}{2024b}]{Maiolino2024b}
{Maiolino} R.,  et~al., 2024b, \mn@doi [\aap] {10.1051/0004-6361/202347640},
  \href {https://scixplorer.org/abs/2024A&A...691A.145M} {691, A145}

\bibitem[\protect\citeauthoryear{{Marshall} et~al.,}{{Marshall}
  et~al.}{2025}]{Marshall2025}
{Marshall} M.~A.,  et~al., 2025, \mn@doi [\aap] {10.1051/0004-6361/202452650},
  \href {https://scixplorer.org/abs/2025A&A...702A..50M} {702, A50}

\bibitem[\protect\citeauthoryear{{Matthee} et~al.,}{{Matthee}
  et~al.}{2024}]{Matthee2024}
{Matthee} J.,  et~al., 2024, \mn@doi [\apj] {10.3847/1538-4357/ad2345}, \href
  {https://scixplorer.org/abs/2024ApJ...963..129M} {963, 129}

\bibitem[\protect\citeauthoryear{{Mazzucchelli} et~al.,}{{Mazzucchelli}
  et~al.}{2023}]{Mazzucchelli2023}
{Mazzucchelli} C.,  et~al., 2023, \mn@doi [\aap] {10.1051/0004-6361/202346317},
  \href {https://scixplorer.org/abs/2023A&A...676A..71M} {676, A71}

\bibitem[\protect\citeauthoryear{{Mehta}, {Regan}  \& {Prole}}{{Mehta}
  et~al.}{2026}]{Mehta2026}
{Mehta} D.~H.,  {Regan} J.~A.,   {Prole} L.,  2026, \mn@doi [Nature Astronomy]
  {10.1038/s41550-025-02767-5}, \href
  {https://scixplorer.org/abs/2026NatAs..10..583M} {10, 583}

\bibitem[\protect\citeauthoryear{{Mena}, {Palomares-Ruiz}, {Villanueva-Domingo}
   \& {Witte}}{{Mena} et~al.}{2019}]{Mena2019}
{Mena} O.,  {Palomares-Ruiz} S.,  {Villanueva-Domingo} P.,   {Witte} S.~J.,
  2019, \mn@doi [\prd] {10.1103/PhysRevD.100.043540}, \href
  {https://scixplorer.org/abs/2019PhRvD.100d3540M} {100, 043540}

\bibitem[\protect\citeauthoryear{{Morishita} et~al.,}{{Morishita}
  et~al.}{2024}]{Morishita2024}
{Morishita} T.,  et~al., 2024, \mn@doi [\apj] {10.3847/1538-4357/ad1404}, \href
  {https://scixplorer.org/abs/2024ApJ...963....9M} {963, 9}

\bibitem[\protect\citeauthoryear{{Mortlock} et~al.,}{{Mortlock}
  et~al.}{2011}]{Mortlock2011}
{Mortlock} D.~J.,  et~al., 2011, \mn@doi [\nat] {10.1038/nature10159}, \href
  {https://scixplorer.org/abs/2011Natur.474..616M} {474, 616}

\bibitem[\protect\citeauthoryear{{Okamoto}, {Gao}  \& {Theuns}}{{Okamoto}
  et~al.}{2008}]{Okamoto2008}
{Okamoto} T.,  {Gao} L.,   {Theuns} T.,  2008, \mn@doi [\mnras]
  {10.1111/j.1365-2966.2008.13830.x}, \href
  {https://scixplorer.org/abs/2008MNRAS.390..920O} {390, 920}

\bibitem[\protect\citeauthoryear{{Pacucci} \& {Rinaldi}}{{Pacucci} \&
  {Rinaldi}}{2026}]{PacucciRinaldi2026}
{Pacucci} F.,  {Rinaldi} P.,  2026, \mn@doi [arXiv e-prints]
  {10.48550/arXiv.2610.18968}, \href
  {https://scixplorer.org/abs/2026arXiv261018968P} {p. arXiv:2610.18968}

\bibitem[\protect\citeauthoryear{{Pacucci} \& {Urry}}{{Pacucci} \&
  {Urry}}{2026}]{PacucciUrry2026}
{Pacucci} F.,  {Urry} C.~M.,  2026, \mn@doi [\apjl] {10.3847/2041-8213/aeaa52},
  \href {https://scixplorer.org/abs/2026ApJ..1010L...2P} {1010, L2}

\bibitem[\protect\citeauthoryear{{Park} \& {Ricotti}}{{Park} \&
  {Ricotti}}{2012}]{Park2012}
{Park} K.,  {Ricotti} M.,  2012, \mn@doi [\apj] {10.1088/0004-637X/747/1/9},
  \href {https://scixplorer.org/abs/2012ApJ...747....9P} {747, 9}

\bibitem[\protect\citeauthoryear{{Pizzati}, {Hennawi}, {Schaye}, {Eilers},
  {Huang}, {Schindler}  \& {Wang}}{{Pizzati} et~al.}{2025}]{Pizzati2025}
{Pizzati} E.,  {Hennawi} J.~F.,  {Schaye} J.,  {Eilers} A.-C.,  {Huang} J.,
  {Schindler} J.-T.,   {Wang} F.,  2025, \mn@doi [\mnras]
  {10.1093/mnras/staf660}, \href
  {https://scixplorer.org/abs/2025MNRAS.539.2910P} {539, 2910}

\bibitem[\protect\citeauthoryear{{Planck Collaboration}}{{Planck
  Collaboration}}{2020}]{Planck2020}
{Planck Collaboration} 2020, \mn@doi [\aap] {10.1051/0004-6361/201833910},
  \href {https://scixplorer.org/abs/2020A&A...641A...6P} {641, A6}

\bibitem[\protect\citeauthoryear{{Reines} \& {Volonteri}}{{Reines} \&
  {Volonteri}}{2015}]{Reines2015}
{Reines} A.~E.,  {Volonteri} M.,  2015, \mn@doi [\apj]
  {10.1088/0004-637X/813/2/82}, \href
  {https://scixplorer.org/abs/2015ApJ...813...82R} {813, 82}

\bibitem[\protect\citeauthoryear{{Salpeter}}{{Salpeter}}{1964}]{Salpeter1964}
{Salpeter} E.~E.,  1964, \mn@doi [\apj] {10.1086/147973}, \href
  {https://scixplorer.org/abs/1964ApJ...140..796S} {140, 796}

\bibitem[\protect\citeauthoryear{{Schindler} et~al.,}{{Schindler}
  et~al.}{2025}]{Schindler2025}
{Schindler} J.-T.,  et~al., 2025, \mn@doi [Nature Astronomy]
  {10.1038/s41550-025-02660-1}, \href
  {https://scixplorer.org/abs/2025NatAs...9.1732S} {9, 1732}

\bibitem[\protect\citeauthoryear{{Scholtz} et~al.,}{{Scholtz}
  et~al.}{2026}]{Scholtz2026}
{Scholtz} J.,  et~al., 2026, \mn@doi [arXiv e-prints]
  {10.48550/arXiv.2603.22277}, \href
  {https://scixplorer.org/abs/2026arXiv260322277S} {p. arXiv:2603.22277}

\bibitem[\protect\citeauthoryear{{Serpico}, {Poulin}, {Inman}  \&
  {Kohri}}{{Serpico} et~al.}{2020}]{Serpico2020}
{Serpico} P.~D.,  {Poulin} V.,  {Inman} D.,   {Kohri} K.,  2020, \mn@doi
  [Physical Review Research] {10.1103/PhysRevResearch.2.023204}, \href
  {https://scixplorer.org/abs/2020PhRvR...2b3204S} {2, 023204}

\bibitem[\protect\citeauthoryear{{Stone}, {Lyu}, {Rieke}, {Alberts}  \&
  {Hainline}}{{Stone} et~al.}{2024}]{Stone2024}
{Stone} M.~A.,  {Lyu} J.,  {Rieke} G.~H.,  {Alberts} S.,   {Hainline} K.~N.,
  2024, \mn@doi [\apj] {10.3847/1538-4357/ad2a57}, \href
  {https://scixplorer.org/abs/2024ApJ...964...90S} {964, 90}

\bibitem[\protect\citeauthoryear{{Taylor} et~al.,}{{Taylor}
  et~al.}{2025a}]{Taylor2025a}
{Taylor} A.~J.,  et~al., 2025a, \mn@doi [\apj] {10.3847/1538-4357/add15b},
  \href {https://scixplorer.org/abs/2025ApJ...986..165T} {986, 165}

\bibitem[\protect\citeauthoryear{{Taylor} et~al.,}{{Taylor}
  et~al.}{2025b}]{Taylor2025b}
{Taylor} A.~J.,  et~al., 2025b, \mn@doi [\apjl] {10.3847/2041-8213/ade789},
  \href {https://scixplorer.org/abs/2025ApJ...989L...7T} {989, L7}

\bibitem[\protect\citeauthoryear{{Tripodi} et~al.,}{{Tripodi}
  et~al.}{2025}]{Tripodi2025}
{Tripodi} R.,  et~al., 2025, \mn@doi [Nature Communications]
  {10.1038/s41467-025-65070-x}, \href
  {https://scixplorer.org/abs/2025NatCo..16.9830T} {16, 9830}

\bibitem[\protect\citeauthoryear{{Tseliakhovich} \& {Hirata}}{{Tseliakhovich}
  \& {Hirata}}{2010}]{Tseliakhovich2010}
{Tseliakhovich} D.,  {Hirata} C.,  2010, \mn@doi [\prd]
  {10.1103/PhysRevD.82.083520}, \href
  {https://scixplorer.org/abs/2010PhRvD..82h3520T} {82, 083520}

\bibitem[\protect\citeauthoryear{{Virtanen} et~al.,}{{Virtanen}
  et~al.}{2020}]{Virtanen2020}
{Virtanen} P.,  et~al., 2020, \mn@doi [Nature Methods]
  {10.1038/s41592-019-0686-2}, \href
  {https://scixplorer.org/abs/2020NaMet..17..261V} {17, 261}

\bibitem[\protect\citeauthoryear{{Wang} et~al.,}{{Wang}
  et~al.}{2021}]{Wang2021}
{Wang} F.,  et~al., 2021, \mn@doi [\apjl] {10.3847/2041-8213/abd8c6}, \href
  {https://scixplorer.org/abs/2021ApJ...907L...1W} {907, L1}

\bibitem[\protect\citeauthoryear{{White}}{{White}}{1984}]{White1984}
{White} S.~D.~M.,  1984, \mn@doi [\apj] {10.1086/162573}, \href
  {https://scixplorer.org/abs/1984ApJ...286...38W} {286, 38}

\bibitem[\protect\citeauthoryear{{Wolf} et~al.,}{{Wolf}
  et~al.}{2026}]{Wolf2026}
{Wolf} J.,  et~al., 2026, \mn@doi [\aap] {10.1051/0004-6361/202662243}, \href
  {https://scixplorer.org/abs/2026A&A...715A.356W} {715, A356}

\bibitem[\protect\citeauthoryear{{Yang} et~al.,}{{Yang}
  et~al.}{2020}]{Yang2020}
{Yang} J.,  et~al., 2020, \mn@doi [\apjl] {10.3847/2041-8213/ab9c26}, \href
  {https://scixplorer.org/abs/2020ApJ...897L..14Y} {897, L14}

\bibitem[\protect\citeauthoryear{{Yue} et~al.,}{{Yue} et~al.}{2024}]{Yue2024}
{Yue} M.,  et~al., 2024, \mn@doi [\apj] {10.3847/1538-4357/ad3914}, \href
  {https://scixplorer.org/abs/2024ApJ...966..176Y} {966, 176}

\bibitem[\protect\citeauthoryear{{Zhang}, {Liu}, {Bromm}, {Jeon},
  {Boylan-Kolchin}  \& {K{\"u}hnel}}{{Zhang} et~al.}{2025}]{ZhangS2025}
{Zhang} S.,  {Liu} B.,  {Bromm} V.,  {Jeon} J.,  {Boylan-Kolchin} M.,
  {K{\"u}hnel} F.,  2025, \mn@doi [\apj] {10.3847/1538-4357/adddb4}, \href
  {https://scixplorer.org/abs/2025ApJ...987..185Z} {987, 185}

\bibitem[\protect\citeauthoryear{{Zhang}, {Jeon}, {Liu}, {Bromm}  \&
  {Natarajan}}{{Zhang} et~al.}{2026a}]{ZhangS2026b}
{Zhang} S.,  {Jeon} J.,  {Liu} B.,  {Bromm} V.,   {Natarajan} P.,  2026a,
  \mn@doi [arXiv e-prints] {10.48550/arXiv.2608.23498}, \href
  {https://scixplorer.org/abs/2026arXiv260823498Z} {p. arXiv:2608.23498}

\bibitem[\protect\citeauthoryear{{Zhang}, {Feng}  \& {An}}{{Zhang}
  et~al.}{2026b}]{ZhangB2026}
{Zhang} B.,  {Feng} W.-X.,   {An} H.,  2026b, \mn@doi [arXiv e-prints]
  {10.48550/arXiv.2609.09078}, \href
  {https://scixplorer.org/abs/2026arXiv260909078Z} {p. arXiv:2609.09078}

\bibitem[\protect\citeauthoryear{{Zhang}, {Liu}, {Bromm}  \&
  {K{\"u}hnel}}{{Zhang} et~al.}{2026c}]{ZhangS2026}
{Zhang} S.,  {Liu} B.,  {Bromm} V.,   {K{\"u}hnel} F.,  2026c, \mn@doi [\apjl]
  {10.3847/2041-8213/ae4bd0}, \href
  {https://scixplorer.org/abs/2026ApJ..1000L..19Z} {1000, L19}

\bibitem[\protect\citeauthoryear{{Zhang}, {Zhang}, {Wu}, {Ho}  \&
  {Wang}}{{Zhang} et~al.}{2026d}]{Zhang2026}
{Zhang} C.,  {Zhang} H.,  {Wu} Q.,  {Ho} L.~C.,   {Wang} J.-M.,  2026d, \mn@doi
  [Nature Astronomy] {10.1038/s41550-026-03001-6}, \href
  {https://scixplorer.org/abs/2026NatAs.tmp..229Z}
  {\href{https://doi.org/10.1038/s41550-026-03001-6}{doi:10.1038/s41550-026-03001-6}}

\bibitem[\protect\citeauthoryear{{Ziparo}, {Gallerani}  \& {Ferrara}}{{Ziparo}
  et~al.}{2025}]{Ziparo2025}
{Ziparo} F.,  {Gallerani} S.,   {Ferrara} A.,  2025, \mn@doi [\jcap]
  {10.1088/1475-7516/2025/04/040}, \href
  {https://scixplorer.org/abs/2025JCAP...04..040Z} {2025, 040}

\bibitem[\protect\citeauthoryear{{Zou} et~al.,}{{Zou} et~al.}{2025}]{Zou2025}
{Zou} F.,  et~al., 2025, \mn@doi [\apj] {10.3847/1538-4357/ae06a1}, \href
  {https://scixplorer.org/abs/2025ApJ...992..176Z} {992, 176}

\makeatother
\end{thebibliography}

\label{lastpage}

\end{document}